\documentclass[a4paper, 10pt, twocolumn]{article} 
\usepackage[british]{babel}
\usepackage{microtype}
\usepackage{amsmath,amsfonts,amsthm}
\usepackage[svgnames,table]{xcolor}
\definecolor{GammaDarkGreen}{rgb}{0.113,0.278,0.2745}
\definecolor{GammaCharcoal}{rgb}{0.0706, 0.0706, 0.0706}
\definecolor{GammaRed}{HTML}{B71325}
\definecolor{GammaGreen}{HTML}{004846}
\usepackage{booktabs}
\usepackage{lastpage}
\usepackage{graphicx}
\usepackage{enumitem}
\setlist{leftmargin=*,itemsep=0.4ex,parsep=0ex,topsep=0.8ex,partopsep=0ex}
\setlist[itemize]{label=\color{GammaRed}$\triangleright$}
\usepackage{sectsty}
\chapterfont{\normalfont\Large\color{GammaRed}}
\sectionfont{\normalfont\Large\color{GammaRed}}
\subsectionfont{\normalfont\large\color{GammaCharcoal}}
\subsubsectionfont{\normalfont\normalsize\color{GammaGreen}}

\usepackage{subfig}

\usepackage{caption}
\DeclareCaptionLabelFormat{abbrevfig}{\color{GammaRed}Fig.\ #2}
\DeclareCaptionLabelFormat{abbrevtab}{\color{GammaRed}Tab.\ #2}
\usepackage[pdftex]{hyperref}
\pdftrailerid{}
\hypersetup{colorlinks=true,linkcolor=GammaDarkGreen,citecolor=GammaDarkGreen,filecolor=GammaDarkGreen,urlcolor=GammaDarkGreen}

\addto\extrasenglish{%
}

\usepackage{geometry}
\usepackage[utf8]{inputenc}
\usepackage[T1]{fontenc}
\IfFileExists{nimbusmononarrow.sty}{\usepackage{nimbusmononarrow}}{}
\usepackage{tgheros}
\usepackage{sansmath}
\usepackage{fancyhdr}
\usepackage{titling}

\newcommand{\authorstyle}[1]{{\large\color{GammaCharcoal}#1}}
\newcommand{\institution}[1]{{\footnotesize\itshape\color{GammaDarkGreen}#1\/}}
\newcommand{\onbehalf}[1]{{\large\color{GammaCharcoal}#1}}

\pretitle{%
    \noindent
    \begin{minipage}[t]{0.63\textwidth}\vspace{20pt}
        \LARGE\color{GammaRed}
}

\posttitle{%
    \end{minipage}%
    \hfill
    \begin{minipage}[t]{0.33\textwidth}\vspace{-50pt}
        \raggedleft
        \includegraphics[width=\linewidth]{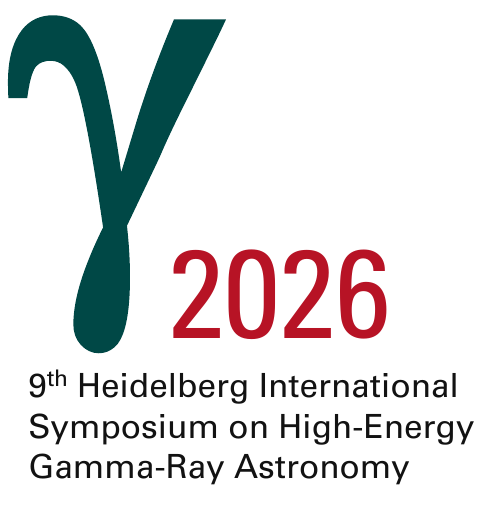}
    \end{minipage}%
}

\preauthor{\color{GammaDarkGreen}}
\postauthor{}
\predate{\begin{flushleft}\large\color{GammaRed}}
\postdate{\par\end{flushleft}}

\usepackage{lettrine}
\usepackage{xstring}
\newcommand{\initial}[1]{\lettrine[lines=2,findent=4pt,nindent=0pt]{\color{GammaRed}\emph{#1}}{}}
\newcommand{\lettrineabstract}[1]{\StrLeft{#1}{1}[\firstletter]\initial{\firstletter}\emph{{\StrGobbleLeft{#1}{1}}}}

\usepackage[backend=bibtex,style=numeric-comp,sorting=none,giveninits=true,citestyle=numeric]{biblatex}
\usepackage[autostyle=true]{csquotes}

\usepackage{tabularx}
\usepackage{threeparttable}
\usepackage{tablefootnote}
\title{
    Probing the transient gamma-ray \\ Universe with LST-1
}

\author{
	\authorstyle{A.~Aguasca-Cabot\textcolor{GammaDarkGreen}{\textsuperscript{1,2}}, P.~Bordas\textcolor{GammaDarkGreen}{\textsuperscript{2}}, I.~Burelli\textcolor{GammaDarkGreen}{\textsuperscript{1}}, M.~de Bony de Lavergne\textcolor{GammaDarkGreen}{\textsuperscript{3}}, A.~López-Oramas\textcolor{GammaDarkGreen}{\textsuperscript{4}}, and M.~Ribó\textcolor{GammaDarkGreen}{\textsuperscript{2}}  \onbehalf{for the CTAO-LST Project}}
	\newline\newline
    {\footnotesize
        \textsuperscript{\color{GammaDarkGreen}1}\institution{Institut de Fisica d’Altes Energies (IFAE), The Barcelona Institute of Science and Technology, Campus UAB, 08193, Bellaterra (Barcelona), Spain.}\\
        \textsuperscript{\color{GammaDarkGreen}2}\institution{Departament de Física Quàntica i Astrofísica, Institut de Ciències del Cosmos, Universitat de Barcelona, IEEC-UB, Martí i Franquès, 1, 08028, Barcelona, Spain.}\\
        \textsuperscript{\color{GammaDarkGreen}3}\institution{Aix Marseille Univ, CNRS/IN2P3, CPPM, Marseille, France.}\\
        \textsuperscript{\color{GammaDarkGreen}4}\institution{Instituto de Astrofísica de Canarias and Departamento de Astrofísica, Universidad de La Laguna, C. Vía Láctea, s/n, 38205, La Laguna, Santa Cruz de Tenerife, Spain.}
    }\\
}

\date{30th December 2026}
\newcommand{\website}{\href{https://plan.events.mpg.de/event/543/}{Proceedings of the 9th Heidelberg Gamma-Ray Symposium}} 

\begin{document}
\sansmath\maketitle
\thispagestyle{fancy}

\lettrineabstract{The Large-Sized Telescopes (LSTs) of the Cherenkov Telescope Array Observatory (CTAO) are designed to detect gamma rays between tens of GeV and a few TeV. Characterised by an excellent sensitivity at a few hundred GeV, an energy threshold as low as 20 GeV, and the capability to repoint rapidly to any location in the sky within $\sim20$ seconds, the LSTs are ideal for transient-source studies up to redshift $z\sim1$. Such transients, including core-collapse supernovae and gamma-ray bursts, produce rich multi-wavelength emission, while a subset may also generate gravitational-wave and high-energy neutrino counterparts. Together, they serve as ideal laboratories for the study of particle acceleration processes as well as radiative and absorption mechanisms in extreme environments. The first LST (LST-1) has already delivered early scientific results from diverse sources during its commissioning phase. In this work, we present an overview of the LST-1 transient science programme and review the main results of the programme during this phase.
}

\section{Introduction}
\label{sect:intro}

The Cherenkov Telescope Array Observatory (CTAO) will comprise three sub-arrays with different telescope types, named Small-, Medium–, and Large-Sized Telescopes (SSTs, MSTs, and LSTs, respectively) to cover an energy range between tens of GeV and hundreds of TeV with better sensitivity, energy and angular resolution than the current generation of imaging atmospheric Cherenkov Telescope facilities \cite{CTA_concept_2013}.

The LST sub-array is optimised for the lowest photon energies in the CTAO range, below hundreds of GeV. The large light-collection area ($\sim$400 m$^2$ per telescope) and sensitive photomultipliers enable gamma-ray detections with energies down to 20 GeV \cite{Abe_2023_LSTPerformance}. Accessing the sub-TeV regime with high sensitivity is critical to detect transient sources and fast variability, since most of them are typically distant and their spectrum is expected to be attenuated due to the photon-photon pair production with the extragalactic background light. Moreover, the LST lightweight design and fast motors allow rapid repointing movements below 20 seconds within $180^\circ$ in azimuth (full technical specifications as described in \cite{LSTstatus_2015ICRC}). As a result, LSTs are well suited for transient science.

While the full LST sub-array was inaugurated on 15 October 2026\footnote{\hyperlink{https://www.ctao.org/news/the-large-sized-telescope-sub-array-is-inaugurated-on-ctao-north/?}{https://www.ctao.org/news/the-large-sized-telescope-sub-array-is-inaugurated-on-ctao-north}}, the first LST (LST-1) has been carrying out regular commissioning observations since 2020. In this work, we provide an overview of the LST transient programme and its key milestones to date. The transient programme is introduced in Sect.~\ref{sect:transient_programme}, while we present specific results on core-collapse supernovae (CCSNe) and gamma-ray bursts (GRBs) in Sect.~\ref{sect:highlights}. Finally, conclusions are presented in Sect.~\ref{sect:conclusions}.

\section{The LST-1 Transient Programme}
\label{sect:transient_programme}

Transient science is one of the most important scientific goals of CTAO \cite{2019scta.book.....C, 2025MNRAS.540..205A}. In this work, we define transients as sources whose putative gamma-ray flux varies over short timescales, rising above the detection flux threshold for a limited time period. Probing the gamma-ray transient emission can shed light on the underlying physical mechanisms, constrain the emission and absorption processes. Moreover, it can constrain the emission regions, as well as offer key insights into cosmic rays and fundamental physics \cite{2019scta.book.....C}. 
In this section, the targets of the transient programme are listed and the different follow-up procedures are described.

\subsection{Targets}
The LST transient programme encompasses a broad range of astrophysical source classes and multi-messenger alerts, covering targets from within Galactic scales, such as stellar flares or Galactic novae, to sources at cosmological distances, including AGN flares and GRBs. Depending on their physical origin and detection channel, we classify them into three categories: Galactic transients, extragalactic transients, and multi-messenger alerts. Table~\ref{tab:transients} summarises the different targets within each category.

\begin{table}[h!]
    \centering
    \begin{threeparttable}
        \begin{tabular}{|m{2.2cm}|m{\dimexpr\columnwidth-2.2cm-4\tabcolsep-3\arrayrulewidth\relax}|}
            \hline
            \rowcolor{lightgray}
            \large{\textbf{Category}} & \large{\textbf{Transient Source/Alert Classes}} \\
            \hline \hline
            \textbf{Galactic transients} & Stellar flares, Galactic novae, gamma-ray binaries, microquasars, and colliding-wind binaries. \\
            \hline
            \textbf{Extragalactic transients} & Fast radio bursts (FRBs), CCSNe, tidal disruption events (TDEs), AGN flares, and GRBs. \\
            \hline
            \textbf{Multi-messenger alerts} & Gravitational wave (GW) and high-energy neutrino events. \\
            \hline
        \end{tabular}
        \caption{Classification of astrophysical transients and multi-messenger alerts.}
        \label{tab:transients}
    \end{threeparttable}
\end{table}

\subsection{Follow-up procedure}
Follow-up observations may be initiated using different channels based on the time criticality and the key information needed for triggering observations. We may divide them into two categories:

\begin{itemize}
    \item \textbf{Fast reaction (seconds -- minutes):} The \textit{Transient Handler} software subsystem \cite{carosi2021followuptransienteventscta} is employed to orchestrate the automatic follow-up procedure of multiple alert notices from the General Coordinates Network (GCN) alert system without needing human intervention. This follow-up procedure is considered for alerts such as GRBs, high-energy neutrinos, stellar flares, fast radio bursts (FRBs), and gravitational waves (GWs).
    \item \textbf{Slow reaction (hours -- days):} Public telegrams from the Transient Name Server (TNS), The Astronomer's Telegram (ATel), VSNET, AAVSO, and GCN circulars are used to assess the need for follow-up observations, requiring human intervention. In addition, observations can be triggered via private channels, such as private memoranda of understanding (MoUs) with partner astronomical facilities or analysis pipelines at other wavelengths performing systematic monitoring. This procedure is suited, for example, for flaring AGN and Galactic transients.
\end{itemize}

\section{Selected LST-1 Transient Results}
\label{sect:highlights}

As described in Sect.~\ref{sect:intro}, the LST design is optimised for observations of fast-evolving events with soft observed spectra, either due to heavily attenuated gamma-ray emission or by an intrinsically soft spectrum due to the limited maximum energy the accelerated particles can attain. This section summarises selected LST-1 results for two source classes exhibiting these features: CCSNe and GRBs. For further information on other transient sources, the reader is referred to \cite{Aguasca2027SEA_transientsLST,seglararroyo2025transientobservationslst1key, Abe_2026_BBH, Abe2026SGR1935, 2025GCN.41067....1P, 2025TNSAN.328....1P, Abe2025_RSOph}, as well as dedicated contributions in these proceedings \cite{Kherlakian2026_TDE2025aarm, Frias2026_WR140, LopezOramas2026_gamma-loud_binaries, Bakshi2026_op313}.

\subsection{Core-collapse supernovae}
CCSNe follow-ups are of growing interest in the very-high-energy (VHE; $E > 100$ GeV) community thanks to the new large time-domain surveys, as well as recent HE detection hints of CCSNe \cite{2018ApJ...854L..18Y,2020ApJ...896L..33X} and the detection of the superluminous SN 2017egm with \textit{Fermi}-LAT \cite{2026A&A...709A.229A}. However, at TeV energies, the emission is expected to be attenuated during the first days/weeks after the explosion due to the bright and hot photosphere. Thus, observations of these sources are focused on times when the photon-photon attenuation is expected to decrease, and the observed gamma-ray flux should reach its maximum value. The lowest VHE gamma-ray energies are expected to become optically thin at earlier times than at higher energies \cite{2022MNRAS.511.3321C}. 

LST-1 conducted targeted follow-up observations of two nearby CCSNe, \mbox{SN 2023ixf} and SN 2024bch, yielding an excess compatible with the background for both datasets. Their VHE emission within the first weeks post-discovery was constrained \cite{Abe2025_SN2024bch, Abe2027_SN2023ixf}.

\subsection{Gamma-ray Bursts}

GRBs are short gamma-ray flashes followed by an afterglow emission. These events constitute a core pillar of the LST science, with over 40 GRBs observed with LST-1, amounting to nearly 100 hours of observation time. 

Currently, five GRB afterglows have been firmly detected at VHE gamma rays \cite{MAGIC190114C, abdalla2019very, HESS190829A, Abe_2023_GRB201216C, LHAASO2023WCDA}. Among them, LST-1 performed follow-up observations of GRB 221009A (the ``Brightest Of All Time'', BOAT), which reached energies up to $13~\rm TeV$, as detected with LHAASO \cite{LHAASO2023KM2A}. Due to bright moonlight conditions, LST-1 initiated observations at $1.33~\rm days$ after the burst. The analysis of the first-night data yielded a $4\sigma$ statistical significance hint of a signal \cite{2025ApJ...988L..42A}. These observations provide the earliest Cherenkov telescope constraints on the VHE afterglow of GRB~221009A at an epoch where the VHE emission is poorly constrained.

\section{Conclusion}
\label{sect:conclusions}

LST-1 is actively observing the transient sky with its low-energy threshold, fast slewing capabilities, and automatic handling of fast-alert follow-up observations through the Transient Handler. Over its commissioning phase, the telescope has yielded key scientific results across a variety of astrophysical source classes.

Integrating the full LST sub-array into regular data-taking commissioning operations represents a major milestone, boosting the sensitivity of the system through stereoscopic observations. The resulting gain in sensitivity will open a new window at sub-TeV energies to faint and fast-evolving sources.

\section*{Acknowledgments}

We gratefully acknowledge financial support from the agencies and organizations listed here: \par\noindent\href{https://lst.iac.es/collaboration/acknowledgments}{https://lst.iac.es/collaboration/acknowledgments}.

\printbibliography[title={References}]

@inproceedings{Kherlakian2026_TDE2025aarm,
  author    = {{Kherlakian}, M. and others},
  title     = "{Follow-up observations of TDE 2025aarm with CTAO-LST and MAGIC}",
  year      = {2026},
  note      = {these proceedings}
}

@inproceedings{Frias2026_WR140,
  author    = {{Frías García-Lago}, F. and others},
  title     = "{Probing the periastron passage of WR 140 at very high energies with MAGIC and LST-1}",
  year      = {2026},
  note      = {these proceedings}
}

@inproceedings{LopezOramas2026_gamma-loud_binaries,
  author    = {{López Oramas}, A. and others},
  title     = "{Highlights on gamma-loud binary systems with the LST-1 and MAGIC telescopes}",
  year      = {2026},
  note      = {these proceedings}
}

@inproceedings{Bakshi2026_op313,
  author    = {{Bakshi}, C. and others},
  title     = "{Blazars at the Edge of the Known VHE Gamma-Ray Universe: Broadband picture of quasar OP 313}",
  year      = {2026},
  note      = {these proceedings}
}

@unpublished{Aguasca2027SEA_transientsLST,
  author = {Aguasca-Cabot, A. and Bordas, P. and Burelli, I. and others},
  title  = {Exploring the Transient Universe with LST-1},
  note   = {In preparation},
  year   = {2027}
}

@ARTICLE{CTA_concept_2013,
       author = {{Acharya}, B.~S. and {Actis}, M. and {Aghajani}, T. and {Agnetta}, G. and {Aguilar}, J. and {Aharonian}, F. and {Ajello}, M. and {Akhperjanian}, A. and {Alcubierre}, M. and {Aleksi{\'c}}, J. and {Alfaro}, R. and {Aliu}, E. and {Allafort}, A.~J. and {Allan}, D. and {Allekotte}, I. and {Amato}, E. and {Anderson}, J. and {Ang{\"u}ner}, E.~O. and {Antonelli}, L.~A. and {Antoranz}, P. and {Aravantinos}, A. and {Arlen}, T. and {Armstrong}, T. and {Arnaldi}, H. and {Arrabito}, L. and {Asano}, K. and {Ashton}, T. and {Asorey}, H.~G. and {Awane}, Y. and {Baba}, H. and {Babic}, A. and {Baby}, N. and {B{\"a}hr}, J. and {Bais}, A. and {Baixeras}, C. and {Bajtlik}, S. and {Balbo}, M. and {Balis}, D. and {Balkowski}, C. and {Bamba}, A. and {Bandiera}, R. and {Barber}, A. and {Barbier}, C. and {Barcel{\'o}}, M. and {Barnacka}, A. and {Barnstedt}, J. and {Barres de Almeida}, U. and {Barrio}, J.~A. and {Basili}, A. and {Basso}, S. and {Bastieri}, D. and {Bauer}, C. and {Baushev}, A. and {Becerra}, J. and {Becherini}, Y. and {Bechtol}, K.~C. and {Becker Tjus}, J. and {Beckmann}, V. and {Bednarek}, W. and {Behera}, B. and {Belluso}, M. and {Benbow}, W. and {Berdugo}, J. and {Berger}, K. and {Bernard}, F. and {Bernardino}, T. and {Bernl{\"o}hr}, K. and {Bhat}, N. and {Bhattacharyya}, S. and {Bigongiari}, C. and {Biland}, A. and {Billotta}, S. and {Bird}, T. and {Birsin}, E. and {Bissaldi}, E. and {Biteau}, J. and {Bitossi}, M. and {Blake}, S. and {Blanch Bigas}, O. and {Blasi}, P. and {Bobkov}, A. and {Boccone}, V. and {Boettcher}, M. and {Bogacz}, L. and {Bogart}, J. and {Bogdan}, M. and {Boisson}, C. and {Boix Gargallo}, J. and {Bolmont}, J. and {Bonanno}, G. and {Bonardi}, A. and {Bonev}, T. and {Bonifacio}, P. and {Bonnoli}, G. and {Bordas}, P. and {Borgland}, A. and {Borkowski}, J. and {Bose}, R. and {Botner}, O. and {Bottani}, A. and {Bouchet}, L. and {Bourgeat}, M. and {Boutonnet}, C. and {Bouvier}, A. and {Brau-Nogu{\'e}}, S. and {Braun}, I. and {Bretz}, T. and {Briggs}, M. and {Bringmann}, T. and {Brook}, P. and {Brun}, P. and {Brunetti}, L. and {Buanes}, T. and {Buckley}, J. and {Buehler}, R. and {Bugaev}, V. and {Bulgarelli}, A. and {Bulik}, T. and {Busetto}, G. and {Buson}, S. and {Byrum}, K. and {Cailles}, M. and {Cameron}, R. and {Camprecios}, J. and {Canestrari}, R. and {Cantu}, S. and {Capalbi}, M. and {Caraveo}, P. and {Carmona}, E. and {Carosi}, A. and {Carr}, J. and {Carton}, P. -H. and {Casanova}, S. and {Casiraghi}, M. and {Catalano}, O. and {Cavazzani}, S. and {Cazaux}, S. and {Cerruti}, M. and {Chabanne}, E. and {Chadwick}, P. and {Champion}, C. and {Chen}, A. and {Chiang}, J. and {Chiappetti}, L. and {Chikawa}, M. and {Chitnis}, V.~R. and {Chollet}, F. and {Chudoba}, J. and {Cie{\'s}lar}, M. and {Cillis}, A. and {Cohen-Tanugi}, J. and {Colafrancesco}, S. and {Colin}, P. and {Colome}, J. and {Colonges}, S. and {Compin}, M. and {Conconi}, P. and {Conforti}, V. and {Connaughton}, V. and {Conrad}, J. and {Contreras}, J.~L. and {Coppi}, P. and {Corona}, P. and {Corti}, D. and {Cortina}, J. and {Cossio}, L. and {Costantini}, H. and {Cotter}, G. and {Courty}, B. and {Couturier}, S. and {Covino}, S. and {Crimi}, G. and {Criswell}, S.~J. and {Croston}, J. and {Cusumano}, G. and {Dafonseca}, M. and {Dale}, O. and {Daniel}, M. and {Darling}, J. and {Davids}, I. and {Dazzi}, F. and {De Angelis}, A. and {De Caprio}, V. and {De Frondat}, F. and {de Gouveia Dal Pino}, E.~M. and {de la Calle}, I. and {De La Vega}, G.~A. and {de los Reyes Lopez}, R. and {De Lotto}, B. and {De Luca}, A. and {de Mello Neto}, J.~R.~T. and {de Naurois}, M. and {de Oliveira}, Y. and {de O{\~n}a Wilhelmi}, E. and {de Souza}, V. and {Decerprit}, G. and {Decock}, G. and {Deil}, C. and {Delagnes}, E. and {Deleglise}, G.},
        title = "{Introducing the CTA concept}",
      journal = {Astroparticle Physics},
         year = 2013,
        month = mar,
       volume = {43},
        pages = {3-18},
          doi = {10.1016/j.astropartphys.2013.01.007},
       adsurl = {https://ui.adsabs.harvard.edu/abs/2013APh....43....3A}
}

@article{LSTstatus_2015ICRC,
  author = "Cortina, Juan  and  Teshima, Masahiro",
  title = "{Status of the Cherenkov Telescope Array Large Size Telescopes }",
  doi = "10.22323/1.236.0943",
  journal = "PoS",
  year = 2016,
  volume = "236",
  pages = "943"
}

@article{Abe_2023_LSTPerformance,
doi = {10.3847/1538-4357/ace89d},
url = {https://dx.doi.org/10.3847/1538-4357/ace89d},
year = {2023},
month = {oct},
publisher = {The American Astronomical Society},
volume = {956},
number = {2},
pages = {80},
author = {{Abe}, H. and {Abe}, K. and {Abe}, S. and {Aguasca-Cabot}, A. and {Agudo}, I. and {Alvarez Crespo}, N. and {Antonelli}, L.~A. and {Aramo}, C. and {Arbet-Engels}, A. and {Arcaro}, C. and {Artero}, M. and {Asano}, K. and {Aubert}, P. and {Baktash}, A. and {Bamba}, A. and {Baquero Larriva}, A. and {Baroncelli}, L. and {Barres de Almeida}, U. and {Barrio}, J.~A. and {Batkovic}, I. and {Baxter}, J. and {Becerra Gonz{\'a}lez}, J. and {Bernardini}, E. and {Bernardos}, M.~I. and {Bernete Medrano}, J. and {Berti}, A. and {Bhattacharjee}, P. and {Biederbeck}, N. and {Bigongiari}, C. and {Bissaldi}, E. and {Blanch}, O. and {Bonnoli}, G. and {Bordas}, P. and {Borghese}, A. and {Bulgarelli}, A. and {Burelli}, I. and {Buscemi}, M. and {Cardillo}, M. and {Caroff}, S. and {Carosi}, A. and {Cassol}, F. and {Cauz}, D. and {Ceribella}, G. and {Chai}, Y. and {Cheng}, K. and {Chiavassa}, A. and {Chikawa}, M. and {Chytka}, L. and {Cifuentes}, A. and {Contreras}, J.~L. and {Cortina}, J. and {Costantini}, H. and {D'Amico}, G. and {Dalchenko}, M. and {De Angelis}, A. and {de Bony de Lavergne}, M. and {De Lotto}, B. and {de Menezes}, R. and {Deleglise}, G. and {Delgado}, C. and {Delgado Mengual}, J. and {della Volpe}, D. and {Dellaiera}, M. and {Depaoli}, D. and {Di Piano}, A. and {Di Pierro}, F. and {Di Tria}, R. and {Di Venere}, L. and {D{\'\i}az}, C. and {Dominik}, R.~M. and {Dominis Prester}, D. and {Donini}, A. and {Dorner}, D. and {Doro}, M. and {Els{\"a}sser}, D. and {Emery}, G. and {Escudero}, J. and {Fallah Ramazani}, V. and {Ferrara}, G. and {Ferrarotto}, F. and {Fiasson}, A. and {Freixas Coromina}, L. and {Fr{\"o}se}, S. and {Fukami}, S. and {Fukazawa}, Y. and {Garcia}, E. and {Garcia L{\'o}pez}, R. and {Gasbarra}, C. and {Gasparrini}, D. and {Geyer}, F. and {Giesbrecht Paiva}, J. and {Giglietto}, N. and {Giordano}, F. and {Giro}, E. and {Gliwny}, P. and {Godinovic}, N. and {Grau}, R. and {Green}, D. and {Green}, J. and {Gunji}, S. and {Hackfeld}, J. and {Hadasch}, D. and {Hahn}, A. and {Hashiyama}, K. and {Hassan}, T. and {Hayashi}, K. and {Heckmann}, L. and {Heller}, M. and {Herrera Llorente}, J. and {Hirotani}, K. and {Hoffmann}, D. and {Horns}, D. and {Houles}, J. and {Hrabovsky}, M. and {Hrupec}, D. and {Hui}, D. and {H{\"u}tten}, M. and {Iarlori}, M. and {Imazawa}, R. and {Inada}, T. and {Inome}, Y. and {Ioka}, K. and {Iori}, M. and {Ishio}, K. and {Iwamura}, Y. and {Jacquemont}, M. and {Jimenez Martinez}, I. and {Jurysek}, J. and {Kagaya}, M. and {Karas}, V. and {Katagiri}, H. and {Kataoka}, J. and {Kerszberg}, D. and {Kobayashi}, Y. and {Kong}, A. and {Kubo}, H. and {Kushida}, J. and {Lainez}, M. and {Lamanna}, G. and {Lamastra}, A. and {Le Flour}, T. and {Linhoff}, M. and {Longo}, F. and {L{\'o}pez-Coto}, R. and {L{\'o}pez-Moya}, M. and {L{\'o}pez-Oramas}, A. and {Loporchio}, S. and {Lorini}, A. and {Luque-Escamilla}, P.~L. and {Majumdar}, P. and {Makariev}, M. and {Mandat}, D. and {Manganaro}, M. and {Manic{\`o}}, G. and {Mannheim}, K. and {Mariotti}, M. and {Marquez}, P. and {Marsella}, G. and {Mart{\'\i}}, J. and {Martinez}, O. and {Mart{\'\i}nez}, G. and {Mart{\'\i}nez}, M. and {Marusevec}, P. and {Mas-Aguilar}, A. and {Maurin}, G. and {Mazin}, D. and {Mestre Guillen}, E. and {Micanovic}, S. and {Miceli}, D. and {Miener}, T. and {Miranda}, J.~M. and {Mirzoyan}, R. and {Mizuno}, T. and {Molero Gonzalez}, M. and {Molina}, E. and {Montaruli}, T. and {Monteiro}, I. and {Moralejo}, A. and {Morcuende}, D. and {Morselli}, A. and {Mrakovcic}, K. and {Murase}, K. and {Nagai}, A. and {Nagataki}, S. and {Nakamori}, T. and {Nickel}, L. and {Nievas}, M. and {Nishijima}, K. and {Noda}, K. and {Nosek}, D. and {Nozaki}, S. and {Ohishi}, M. and {Ohtani}, Y. and {Oka}, T. and {Okazaki}, N. and {Okumura}, A. and {Orito}, R. and {Otero-Santos}, J. and {Palatiello}, M. and {Paneque}, D.},
title = {Observations of the Crab Nebula and Pulsar with the Large-sized Telescope Prototype of the Cherenkov Telescope Array},
journal = {The Astrophysical Journal},
}

@article{Abe2025_RSOph,
       author = {{Abe}, K. and {Abe}, S. and {Abhishek}, A. and {Acero}, F. and {Aguasca-Cabot}, A. and {Agudo}, I. and {Alispach}, C. and {Alvarez Crespo}, N. and {Ambrosino}, D. and {Antonelli}, L.~A. and {Aramo}, C. and {Arbet-Engels}, A. and {Arcaro}, C. and {Asano}, K. and {Aubert}, P. and {Baktash}, A. and {Balbo}, M. and {Bamba}, A. and {Baquero Larriva}, A. and {Barres de Almeida}, U. and {Barrio}, J.~A. and {Barrios Jim{\'e}nez}, L. and {Batkovic}, I. and {Baxter}, J. and {Becerra Gonz{\'a}lez}, J. and {Bernardini}, E. and {Bernete}, J. and {Berti}, A. and {Bezshyiko}, I. and {Bhattacharjee}, P. and {Bigongiari}, C. and {Bissaldi}, E. and {Blanch}, O. and {Bonnoli}, G. and {Bordas}, P. and {Borkowski}, G. and {Brunelli}, G. and {Bulgarelli}, A. and {Bunse}, M. and {Burelli}, I. and {Burmistrov}, L. and {Buscemi}, M. and {Cardillo}, M. and {Caroff}, S. and {Carosi}, A. and {Carrasco}, M.~S. and {Cassol}, F. and {Castrej{\'o}n}, N. and {Cerasole}, D. and {Ceribella}, G. and {Chai}, Y. and {Cheng}, K. and {Chiavassa}, A. and {Chikawa}, M. and {Chon}, G. and {Chytka}, L. and {Cicciari}, G.~M. and {Cifuentes}, A. and {Contreras}, J.~L. and {Cortina}, J. and {Costantini}, H. and {Da Vela}, P. and {Dalchenko}, M. and {Dazzi}, F. and {De Angelis}, A. and {de Bony de Lavergne}, M. and {De Lotto}, B. and {de Menezes}, R. and {Del Burgo}, R. and {Del Peral}, L. and {Delgado}, C. and {Delgado Mengual}, J. and {della Volpe}, D. and {Dellaiera}, M. and {Di Piano}, A. and {Di Pierro}, F. and {Di Tria}, R. and {Di Venere}, L. and {D{\'\i}az}, C. and {Dominik}, R.~M. and {Dominis Prester}, D. and {Donini}, A. and {Dore}, D. and {Dorner}, D. and {Doro}, M. and {Eisenberger}, L. and {Els{\"a}sser}, D. and {Emery}, G. and {Escudero}, J. and {Fallah Ramazani}, V. and {Ferrarotto}, F. and {Fiasson}, A. and {Foffano}, L. and {Freixas Coromina}, L. and {Fr{\"o}se}, S. and {Fukazawa}, Y. and {Garcia L{\'o}pez}, R. and {Gasbarra}, C. and {Gasparrini}, D. and {Geyer}, D. and {Giesbrecht Paiva}, J. and {Giglietto}, N. and {Giordano}, F. and {Gliwny}, P. and {Godinovic}, N. and {Grau}, R. and {Green}, D. and {Green}, J. and {Gunji}, S. and {G{\"u}nther}, P. and {Hackfeld}, J. and {Hadasch}, D. and {Hahn}, A. and {Hassan}, T. and {Hayashi}, K. and {Heckmann}, L. and {Heller}, M. and {Herrera Llorente}, J. and {Hirotani}, K. and {Hoffmann}, D. and {Horns}, D. and {Houles}, J. and {Hrabovsky}, M. and {Hrupec}, D. and {Hui}, D. and {Iarlori}, M. and {Imazawa}, R. and {Inada}, T. and {Inome}, Y. and {Inoue}, S. and {Ioka}, K. and {Iori}, M. and {Iuliano}, A. and {Jahanvi}, J. and {Jimenez Martinez}, I. and {Jimenez Quiles}, J. and {Jurysek}, J. and {Kagaya}, M. and {Kalashev}, O. and {Karas}, V. and {Katagiri}, H. and {Kataoka}, J. and {Kerszberg}, D. and {Kobayashi}, Y. and {Kohri}, K. and {Kong}, A. and {Kubo}, H. and {Kushida}, J. and {Lacave}, B. and {Lainez}, M. and {Lamanna}, G. and {Lamastra}, A. and {Lemoigne}, L. and {Linhoff}, M. and {Longo}, F. and {L{\'o}pez-Coto}, R. and {L{\'o}pez-Moya}, M. and {L{\'o}pez-Oramas}, A. and {Loporchio}, S. and {Lorini}, A. and {Lozano Bahilo}, J. and {Luciani}, H. and {Luque-Escamilla}, P.~L. and {Majumdar}, P. and {Makariev}, M. and {Mallamaci}, M. and {Mandat}, D. and {Manganaro}, M. and {Manic{\`o}}, G. and {Mannheim}, K. and {Marchesi}, S. and {Mariotti}, M. and {Marquez}, P. and {Marsella}, G. and {Mart{\'\i}}, J. and {Martinez}, O. and {Mart{\'\i}nez}, G. and {Mart{\'\i}nez}, M. and {Mas-Aguilar}, A. and {Maurin}, G. and {Mazin}, D. and {M{\'e}ndez-Gallego}, J. and {Menon}, S. and {Mestre Guillen}, E. and {Micanovic}, S. and {Miceli}, D. and {Miener}, T. and {Miranda}, J.~M. and {Mirzoyan}, R. and {Mizuno}, T. and {Molero Gonzalez}, M. and {Molina}, E. and {Montaruli}, T. and {Moralejo}, A. and {Morcuende}, D. and {Morselli}, A. and {Moya}, V. and {Muraishi}, H. and {Nagataki}, S. and {Nakamori}, T.},
        title = "{Detection of RS Oph with LST-1 and modelling of its HE/VHE gamma-ray emission}",
      journal = {Astronomy and Astrophysics},
         year = 2025,
        month = mar,
       volume = {695},
          eid = {A152},
        pages = {A152},
          doi = {10.1051/0004-6361/202452447},
archivePrefix = {arXiv},
       eprint = {2503.13283},
 primaryClass = {astro-ph.HE},
       adsurl = {https://scixplorer.org/abs/2025A&A...695A.152A}
}

@BOOK{2019scta.book.....C,
       author = {{Cherenkov Telescope Array Consortium} and {Acharya}, B.~S. and {Agudo}, I. and {Al Samarai}, I. and {Alfaro}, R. and {Alfaro}, J. and {Alispach}, C. and {Alves Batista}, R. and {Amans}, J. -P. and {Amato}, E. and {Ambrosi}, G. and {Antolini}, E. and {Antonelli}, L.~A. and {Aramo}, C. and {Araya}, M. and {Armstrong}, T. and {Arqueros}, F. and {Arrabito}, L. and {Asano}, K. and {Ashley}, M. and {Backes}, M. and {Balazs}, C. and {Balbo}, M. and {Ballester}, O. and {Ballet}, J. and {Bamba}, A. and {Barkov}, M. and {Barres de Almeida}, U. and {Barrio}, J.~A. and {Bastieri}, D. and {Becherini}, Y. and {Belfiore}, A. and {Benbow}, W. and {Berge}, D. and {Bernardini}, E. and {Bernardini}, M.~G. and {Bernardos}, M. and {Bernl{\"o}hr}, K. and {Bertucci}, B. and {Biasuzzi}, B. and {Bigongiari}, C. and {Biland}, A. and {Bissaldi}, E. and {Biteau}, J. and {Blanch}, O. and {Blazek}, J. and {Boisson}, C.},
        title = {Science with the Cherenkov Telescope Array},
         year = 2019,
          doi = {10.1142/10986},
       adsurl = {https://ui.adsabs.harvard.edu/abs/2019scta.book.....C}
}

@ARTICLE{2025TNSAN.328....1P,
       author = {{Paneque}, D. and {Teshima}, M. and {Kherlakian}, M. and {Simongini}, A. and {Katagiri}, H. and {Schiavone}, F. and {Menon}, S. and {Inoue}, S. and {Martins}, V.~B.},
        title = "{Gamma-ray upper limits the on the rising phase of TDE 2025aarm from observations by the MAGIC and LST-1 telescopes}",
      journal = {Transient Name Server AstroNote},
         year = 2025,
        month = nov,
       volume = {328},
        pages = {1},
       adsurl = {https://ui.adsabs.harvard.edu/abs/2025TNSAN.328....1P}
}

@article{LHAASO2023KM2A,
author = {{LHAASO Collaboration}},
title = {Very high-energy gamma-ray emission beyond 10 TeV from GRB 221009A},
journal = {Science Advances},
volume = {9},
number = {46},
pages = {eadj2778},
year = {2023},
doi = {10.1126/sciadv.adj2778},
URL = {https://www.science.org/doi/abs/10.1126/sciadv.adj2778},
eprint = {https://www.science.org/doi/pdf/10.1126/sciadv.adj2778},
}

%% Full authors list for collaborations (remove when needed)
\clearpage
\onecolumn
\section*{Full Author List: CTAO-LST Collaboration}
\scriptsize
\noindent
\vskip1cm
% LST
\tiny{\noindent
K.~Abe$^{1}$,
S.~Abe$^{2}$,
A.~Abhishek$^{3}$,
F.~Acero$^{4,5}$,
A.~Aguasca-Cabot$^{6}$,
I.~Agudo$^{7}$,
I.~Albanese$^{8,9}$,
D.~Ambrosino$^{10}$,
F.~Ambrosino$^{11}$,
L.~A.~Antonelli$^{11}$
% ...
}\\

\tiny{\noindent$^{1}${Department of Physics, Tokai University, 4-1-1, Kita-Kaname, Hiratsuka, Kanagawa 259-1292, Japan}.
$^{2}${Division of Physics and Astronomy, Graduate School of Science, Kyoto University, Sakyo-ku, Kyoto, 606-8502, Japan}.
$^{3}${INFN and Università degli Studi di Siena, Dipartimento di Scienze Fisiche, della Terra e dell'Ambiente (DSFTA), Sezione di Fisica, Via Roma 56, 53100 Siena, Italy}.
$^{4}${Université Paris-Saclay, Université Paris Cité, CEA, CNRS, AIM, F-91191 Gif-sur-Yvette Cedex, France}.
$^{5}${FSLAC IRL 2009, CNRS/IAC, La Laguna, Tenerife, Spain}.
$^{6}${Institut de Fisica d'Altes Energies (IFAE), The Barcelona Institute of Science and Technology, Campus UAB, 08193 Bellaterra (Barcelona), Spain}.
$^{7}${Instituto de Astrofísica de Andalucía-CSIC, Glorieta de la Astronomía s/n, 18008, Granada, Spain}.
$^{8}${Centro di Ateneo di Studi e Attività Spaziali “Giuseppe Colombo”, Via Venezia 1, I-35131 Padova - Italy}.
$^{9}${INFN Sezione di Padova and Università degli Studi di Padova, Via Marzolo 8, 35131 Padova, Italy}.
$^{10}${INFN Sezione di Napoli, Via Cintia, ed. G, 80126 Napoli, Italy}.
$^{11}${INAF - Osservatorio Astronomico di Roma, Via di Frascati 33, 00040, Monteporzio Catone, Italy}.
% ...
}

\end{document}